\documentclass[conference]{IEEEtran}
\IEEEoverridecommandlockouts
\usepackage{amsmath,amssymb,amsfonts}
\usepackage{graphicx}
\usepackage{booktabs}
\usepackage{multirow}
\usepackage{cite}
\usepackage{url}

\begin{document}

\title{When Metric Becomes Target:
Real-World Target Speaker Extraction with Pseudo-Label Self-Training
}

\author{\IEEEauthorblockN{Li Li$^*$ and Shogo Seki$^*$}
\IEEEauthorblockA{AI Lab, CyberAgent, Inc., Tokyo, Japan}
\thanks{$^*$ Equal contributions}
}

\maketitle

\begin{abstract}
This paper describes the CARTSE systems submitted to both the online and offline tracks of the Real-World Target Speaker Extraction (REAL-TSE) Challenge. 
Both systems keep the architecture of the official band-split RNN baseline nearly unchanged and instead invest in the training recipe: large-scale simulated pre-training, a pseudo-label generation-and-filtering pipeline for unlabeled real recordings, and multi-stage fine-tuning with multiple metric-aware objectives. 
The recipe amounts to self-training, as the model trained at each stage generates the pseudo-labels for the next.
On the official leaderboard, both systems improve over the official baselines on all four ranking metrics by large margins, and the online system is verified to stream within a 22.9\,ms effective future dependency.
The online and offline systems achieved 1st place and 3rd place in Tracks 1 and 2, respectively.
We distill three lessons: (i) carefully generated and filtered pseudo-labels, not architecture, drive most of the gain on real data; 
(ii) self-training is effective, but metric-aware losses and metric-based filtering built on the evaluation models risk overfitting the evaluators themselves, with metric gains no longer reflecting perceptual quality; 
and (iii) a base model pre-trained on large-scale simulated data is a prerequisite.
\end{abstract}


\section{Introduction}
Target speaker extraction (TSE) isolates the speech of an enrolled speaker from a mixture, guided by an enrollment utterance of that speaker \cite{speakerbeam}. The REAL-TSE Challenge \cite{realtse}\footnote{The cited report was updated one day before the paper submission deadline, adding the OVRL over-optimization finding and the P808 metric change. The analysis in Section~\ref{sec:discussion} was developed independently and reported to the organizers during the post-submission analysis period.} moves TSE from simulated mixtures to genuine in-the-wild recordings, where the enrollment and the mixture are noisy and captured by different devices. These conditions break the clean-reference assumption of classical TSE training. Track~1 (online TSE) additionally requires a streaming separator with less than 100\,ms of effective latency, while Track~2 (offline TSE) allows full-context processing. 
Systems are ranked by the unweighted mean of the dense ranks of four metrics: token error rate (TER), enrollment-to-output speaker-embedding cosine similarity (SIM), DNSMOS P.835 overall quality (OVRL)\footnote{Changed to P808 \cite{dnsmosp808} after the leaderboard closed.} \cite{dnsmos}, and a voice-activity timing ratio F1.

This paper presents the 
\textbf{CyberAgent Real-World TSE (CARTSE)} systems
to both tracks. Rather than proposing a novel architecture, both systems retain the official band-split RNN (BSRNN) \cite{bsrnn} baseline with a time-frequency enrollment map (TF-Map) and context-embedding conditioning \cite{tfmap}, with only minor modifications, and concentrate on the data and training recipe.
Our message is therefore less about the system than about what made it work and where it started to fail:
\begin{enumerate}
    \item With the architecture almost unchanged, careful pseudo-target generation and filtering improve every leaderboard metric by a large margin.
    \item Regenerating pseudo-targets with a stronger checkpoint from the previous stage raises target quality further. However, because evaluation models appear in both training losses and filtering rules, the final model partially overfits these evaluators. In particular, OVRL gains cease to fully reflect perceptual improvement. That is, the model falls victim to Goodhart's law \cite{goodhart, pesqetarian}.
    \item We experimentally found that directly fine-tuning the released baseline on real pseudo-labeled data failed, whereas the same recipe succeeded once the base model was pre-trained on a large, diverse simulated corpus.
\end{enumerate}

\section{System Architecture}
Both tracks share the same two-module design, following the official challenge baseline: a BSRNN separator with TF-Map and context-embedding conditioning \cite{tfmap}, and an ECAPA-TDNN \cite{ecapa} speaker encoder.

\textbf{Separator:} The mixture is transformed by short-time Fourier transform (STFT) with a window length of 512 and 1/4 hop into a real/imaginary spectrogram. TF-Map is then concatenated. The result is split into 32 sub-bands with sub-band normalization, yielding a feature tensor that the frame-level speaker embedding modulates by element-wise multiplication, i.e., context fusion. The separator stacks 6 repeats of BSRNN blocks, emits a complex band mask, and inverts the masked spectrogram by inverse STFT to produce the estimate.

\textbf{Track differences:} The offline separator is bidirectional and adds a third conditioning path, an \emph{intermediate-block (deep) fusion} that re-injects the projected speaker embedding at the input of block~3. The online separator is made causal by a unidirectional temporal RNN with cumulative layer normalization (cLN) \cite{cln}. The band-communication RNN stays bidirectional since it operates across frequency within a frame. With no look-ahead frames, the algorithmic latency is window\,$-$\,hop (24\,ms) plus one hop (8\,ms) of buffering, which is confirmed by a perturbation test showing an effective future dependency of 22.2--23.7\,ms with mean of 22.9\,ms.

\textbf{Speaker encoder:} A bilingual ECAPA-TDNN is retrained on VoxCeleb2-dev \cite{voxceleb2} and CN-Celeb1/2 \cite{cnceleb} with noise, reverberation, and speed-perturbation augmentation, then domain fine-tuned on real enrollment clips and target-only segments, mixed 1:1 with the simulated data to avoid forgetting. To add robustness against enrollment--mixture device mismatch, each enrollment is passed through a random RMS-preserving equalizer combining a spectral tilt, a random spline EQ, and band limiting, simulating a different recording device.

\section{Pseudo-Label Generation and Filtering}
\label{sec:data}
Real recording corpora provide no clean per-speaker references, so our fine-tuning targets are \emph{pseudo-targets} generated by a teacher model and quality-filtered. Following REAL-T \cite{realt}, we use the official train splits of AISHELL-4 \cite{aishell4}, AliMeeting \cite{alimeeting}, AMI \cite{ami}, and CHiME-6 \cite{chime6}, and dev/eval splits are never used. Each training example pairs the mixture and an enrollment with the generated pseudo-target.
\textbf{Iterative pseudo-label generation:} The corpus is refined over three rounds, each regenerated by a stronger teacher. Round-1 targets are produced by guided source separation (GSS) \cite{gss} on the original far-field multichannel signals and round-2 targets by an earlier TSE model trained on the GSS targets. Round-3 is the self-training round, where the separator fine-tuned on round-2 regenerates the targets it is subsequently trained on. 
The online system is fine-tuned on the round-3 corpus with the offline system as its teacher.
\textbf{Filtering:} A pseudo-target is kept only if it passes four predefined criteria: (i) $\Delta$OVRL $>0$ over the mixture; (ii) OVRL $\geq 2.2$; (iii) VAD-timing precision $\geq 0.80$ under the official FireRedVAD \cite{fireredasr}; (iv) TER $<0.6$ under the official Zipformer ASR \cite{zipformer}. Criterion (iv) is applied only in rounds 2 and 3. Clip counts and pseudo-label quality of the kept corpus are shown in Table~\ref{tab:rounds}.

\begin{table}[t]
\caption{Real pseudo-target corpus rounds. Median is the per-clip median OVRL / VAD precision / TER / UTMOS over kept corpus.}
\label{tab:rounds}
\vspace{-2pt}
\centering
\footnotesize
\setlength{\tabcolsep}{3pt}
\begin{tabular}{lllc}
\toprule
Round & Teacher & \# clips (hours) & Median \\
\midrule
round-1 & GSS & 1{,}624 (7.2\,h) & 2.58 / 0.95 / 0.18 / 1.58 \\
round-2 & TSE trained on GSS & 7{,}149 (34.6\,h) & 2.86 / 0.97 / 0.22 / 1.85 \\
round-3 & offline S1 model & 7{,}710 (37.9\,h) & 3.06 / 0.97 / 0.22 / 2.06 \\
\bottomrule
\end{tabular}
\end{table}

\section{Training}
\label{sec:training}
\textbf{Dataset:} We use LibriSpeech train-100 \cite{librispeech} along with the URGENT Challenge 2025 speech set \cite{urgent2025}, including EARS \cite{ears}, VCTK \cite{vctk}, WSJ \cite{wsj0,wsj1}, DNS5 \cite{dns5}, and LibriTTS \cite{libritts}. Dataset is filtered by OVRL/SIG/BAK \cite{dnsmos} $\ge 3.0$ and UTMOS \cite{utmos} $\ge 3.0$, resulting 4{,}240 speakers and 498{,}665 utterances in total.
Noise is drawn from a 180{,}264-clip pool, comprising DNS5, FSD50k \cite{fsd50k}, FMA \cite{fma}, and WHAM! \cite{wham} from URGENT 2025, and MUSAN \cite{musan}, with an 8-environment DEMAND \cite{demand} auxiliary source for out-of-domain generalization. The room impulse response (RIR) pool contains 40{,}248 real-recorded clips from SLR28 \cite{slr28}, including RWCP \cite{rwcp} and the Aachen impulse response database (AIR) \cite{air}.

\textbf{Simulated pre-training:} The base separator is pre-trained from the baseline with dynamic mixing of the speech and noise corpora above. Mixtures draw 1/2/3 speakers with probabilities $[0.1,0.6,0.3]$ at a target-to-interference ratio of $[-5,5]$\,dB, with a reverberant target whose RIR is simulated with $RT_{60}$ set at 0.05--0.3\,s, and a signal-to-noise ratio (SNR) of $[5,15]$\,dB. About 38\% of mixtures are target-absent, drawn independently as distractor enrollment (35\%) and noise-only mixture (5\%), so the model learns to output silence when the target is absent. The reverberation and noise augmentation probabilities for the enrollment are 0.5 each, with half drawn from the above RIR pool.
The objective is a joint loss \cite{gca}: target-present chunks maximize a modified scale-invariant signal-to-distortion ratio (SI-SDR) \cite{sisdr} loss with a soft threshold $\tau=10^{-3}$ for reconstruction, while target-absent chunks are driven to silence by an energy loss with a weight of 2. This large, diverse pre-training proved decisive: applying the identical real-data fine-tuning recipe directly to the released baseline, trained on a narrower dataset, failed to make any improvement.

\textbf{Real-recording fine-tuning:} Fine-tuning uses the pseudo-labeled real corpora (Section~\ref{sec:data}), keeping the real mixture intact and only adding noise with probability 0.4 at an SNR of $[5,20]$\,dB to generalize to unseen noise environments. A light channel-gap augmentation perturbs only the enrollment by adding noise and reverberation, each with probability 0.2, against the enrollment--mixture device mismatch.
All real-data fine-tuning splits the main loss by the per-frame target activity. Target-active (TA) frames use the SI-SDR loss and a multi-resolution STFT (MRSTFT) loss \cite{mrstft} defined as log-magnitude L1 with window size of \{512, 1024, 2048\} and 1/4 hop, weighted 0.5 and 1.0, respectively. Target-silent (TS) frames use an energy penalty with a weight of 0.01.
\textbf{Auxiliary losses:} Weighted auxiliary losses through frozen networks are summed on top: speaker consistency (WeSpeaker \cite{wespeaker} cosine distance between the output and the enrollment; wespk), mel-filterbank L1 (mel), direct DNSMOS OVRL maximization (dnsmos), binary cross-entropy (BCE) on a mel-domain VAD prediction head (pvad), Zipformer feature matching on the last layer (zip-asr) or multiple layers (zml), FireRedVAD feature matching (fireredvad), teacher-forced Whisper \cite{whisper} cross-entropy (whisper), and a differentiable soft-F1 surrogate of RATIO-F1 (soft-f1). Several of these are proxies of the official evaluation models.

\textbf{Online (Track 1) recipe:} The causal separator, initialized from the official causal baseline and pre-trained as above (C0), is fine-tuned in two stages on the round-3 corpus (3\,s chunks, batch 12, lr 1e-4$\to$1e-5). C1 (80 epochs) uses speaker-consistency 3.0, mel-filterbank 3.0, and DNSMOS 1.0; C2 (40 epochs) adds the multi-layer Zipformer feature loss (zml) with weight 8.0. The submission is the last C2 checkpoint.

\textbf{Offline (Track 2) staged recipe:} Table~\ref{tab:stages} lists the stages. Each stage starts from the DEV-best checkpoint of the previous one. The stage-1 (round-2) model, averaged over its best-5 DEV checkpoints, serves as the self-training teacher that regenerates the round-3 corpus. The final stage launches four parallel fine-tunes differing only in the whisper-CE and wespeaker weights, $(2,5)$, $(2,8)$, $(3,8)$, $(2,11)$, since we found the TER--SIM trade-off the hardest to balance. Each run keeps the average of its best-3 checkpoints, and the submission is their equal-weight parameter average, i.e., a model soup \cite{soup}.

\begin{table}[t]
\caption{Offline model (Track 2) training stages. Sched.\ is chunk length / batch / epochs / learning rate.}
\label{tab:stages}
\vspace{-2pt}
\centering
\resizebox{\columnwidth}{!}{%
\begin{tabular}{lllp{3.6cm}}
\toprule
Stage & Data & Sched. & Auxiliary losses and weights \\
\midrule
S1 & round-2 & 3\,s/12/80/1e-4$\to$1e-5 & wespk 1.5, dnsmos 0.1, zip-asr 1.0, fireredvad 0.05 \\
S2 & round-3 & 2--30\,s/2/80/1e-4$\to$1e-5 & wespk 3.0, mel 3.0, dnsmos 1.0, pvad 1.0, whisper 1.0 \\
S3 & round-3 & 2--30\,s/2/40/3e-5$\to$1e-6 & wespk 5.0, mel 1.0, dnsmos 0.5, pvad 1.0, whisper 2.0 \\
S4 ($\times$4) & round-3 & 2--30\,s/2/80/5e-5$\to$1e-5 & mel 1.0, dnsmos 0.5, soft-f1 5.0, whisper+wespk per run \\
S5 (soup) & --- & --- & equal-weight parameter average \\
\bottomrule
\end{tabular}}
\end{table}

\section{Results}
\begin{table}[t]
\caption{Official DEV and EVAL (leaderboard) results for both tracks, with per-stage DEV scores. TFMAP and EMB denote the official baselines of each track (causal for Track 1). TFMAP is our initialization. S4 shows the min--max range over the four diversely-weighted runs.}
\label{tab:results}
\vspace{-2pt}
\centering
\footnotesize
\setlength{\tabcolsep}{3pt}
\renewcommand{\arraystretch}{0.85}
\begin{tabular}{llccccc}
\toprule
& \multirow{2}{*}{System} & \multirow{2}{*}{TER$\downarrow$} & \multirow{2}{*}{SIM$\uparrow$} & \multirow{2}{*}{F1$\uparrow$} & \multicolumn{2}{c}{DNSMOS} \\
\cmidrule(lr){6-7}
& & & & & P808$\uparrow$ & OVRL$\uparrow$ \\
\midrule
\multicolumn{7}{c}{\emph{Track 1 (online)}}\\
\multirow{5}{*}{DEV} & TFMAP & 0.652 & 0.535 & 0.844 & 2.76 & 1.56 \\
 & EMB & 0.705 & 0.492 & 0.829 & 2.69 & 1.63 \\
 & C0 (sim base) & 0.617 & 0.469 & 0.852 & 3.02 & 2.09 \\
 & C1 & 0.569 & 0.569 & 0.859 & 3.10 & 3.43 \\
 & C2 = CARTSE & \textbf{0.514} & \textbf{0.565} & \textbf{0.864} & \textbf{3.07} & \textbf{3.39} \\
\midrule
\multirow{3}{*}{EVAL} & TFMAP & 0.805 & 0.456 & 0.836 & 2.79 & 1.67 \\
 & EMB & 0.809 & 0.422 & 0.821 & 2.74 & 1.71 \\
 & CARTSE & \textbf{0.699} & \textbf{0.504} & \textbf{0.848} & \textbf{3.07} & \textbf{3.44} \\
\midrule
\multicolumn{7}{c}{\emph{Track 2 (offline)}}\\
\multirow{8}{*}{DEV} & TFMAP & 0.703 & 0.521 & 0.838 & 2.72 & 1.50 \\
 & EMB & 0.693 & 0.501 & 0.841 & 2.82 & 1.66 \\
 & S0 (sim base) & 0.549 & 0.509 & 0.867 & 3.03 & 2.08 \\
 & S1 (round-2 FT) & 0.474 & 0.584 & 0.872 & 3.03 & 2.79 \\
 & S2 & 0.458 & 0.568 & 0.874 & 3.16 & 3.49 \\
 & S3 & 0.457 & 0.589 & 0.879 & 3.12 & 3.38 \\
 & S4 ($\times$4) & .46--.49 & .59--.63 & .89--.90 & 3.07--3.13 & 3.26--3.40 \\
 & S5 = CARTSE & \textbf{0.462} & \textbf{0.614} & \textbf{0.895} & \textbf{3.10} & \textbf{3.35} \\
\midrule
\multirow{3}{*}{EVAL} & TFMAP & 0.838 & 0.443 & 0.829 & 2.76 & 1.61 \\
 & EMB & 0.829 & 0.417 & 0.829 & 2.88 & 1.84 \\
 & CARTSE & \textbf{0.651} & \textbf{0.544} & \textbf{0.857} & \textbf{3.14} & \textbf{3.36} \\
\bottomrule
\end{tabular}
\end{table}

Table~\ref{tab:results} reports the official DEV and EVAL results of both tracks, including P808. With an almost identical architecture to the TFMAP baseline from which they are initialized, both systems improve on all four metrics on both splits, most markedly in terms of OVRL (offline EVAL OVRL 1.61$\to$3.36 and online 1.67$\to$3.44) and TER (offline EVAL TER 0.84$\to$0.65 and online 0.81$\to$0.70). Since the architectural change is limited to the deep-fusion injection in the offline system only, essentially all of the gain is attributable to the pre-training corpus, the pseudo-label pipeline, and the multi-stage fine-tuning. 
Table~\ref{tab:eval_breakdown} breaks down the EVAL scores. The seen--unseen gap appears almost entirely in SIM and P808, while OVRL is nearly flat across subsets. One possible reason for the SIM degradation is the unseen enrollment--mixture device gap, indicating the need for a heavier channel-gap augmentation in real-recording fine-tuning. A similar pattern holds across languages, with Chinese sessions showing lower SIM but comparable OVRL and P808.
All evaluation models used as training objectives were applied only to eligible training data, and the evaluation set was processed by a single fixed system.

\begin{table}[t]
\caption{EVAL breakdown by subset: seen (EVAL-1) vs.\ unseen (EVAL-2) recording conditions, and English vs.\ Chinese sessions. Subset scores are reported as SIM$\uparrow$ / DNSMOS P808$\uparrow$ / DNSMOS OVRL$\uparrow$.}
\label{tab:eval_breakdown}
\centering
\footnotesize
\setlength{\tabcolsep}{4pt}
\begin{tabular}{lcc}
\toprule
Subset & Track 1 (online) & Track 2 (offline) \\
\midrule
EVAL (all)      & 0.504 / 3.07 / 3.44 & 0.544 / 3.14 / 3.36 \\
\midrule
EVAL-1 (seen)   & 0.567 / 3.15 / 3.43 & 0.601 / 3.19 / 3.41 \\
EVAL-2 (unseen) & 0.462 / 3.01 / 3.44 & 0.506 / 3.10 / 3.33 \\
\midrule
EVAL-EN         & 0.519 / 3.09 / 3.44 & 0.553 / 3.14 / 3.38 \\
EVAL-CH         & 0.478 / 3.03 / 3.44 & 0.528 / 3.14 / 3.33 \\
\bottomrule
\end{tabular}
\end{table}

\section{Discussion: When Metric Becomes Target}
\label{sec:discussion}
Our recipe embeds the evaluation models twice: as differentiable training losses (DNSMOS, Zipformer, FireRedVAD, WeSpeaker) and as pseudo-label filtering rules (OVRL, VAD precision, TER). This double usage is what makes the recipe effective on the original leaderboard and what eventually turns it against itself. Across the later fine-tuning stages, we observed the signature of Goodhart's law, most notably on DNSMOS, where OVRL continues to improve while human listening suggests that perceptual quality saturates and, in some outputs, degrades with audible artifacts that DNSMOS does not penalize. 
It has been reported that DNSMOS is unreliable on real recordings, which differ from its training conditions \cite{udase}.
In particular, heavily weighted auxiliary losses relative to the signal-level reconstruction loss push the model toward over-suppression.
Two mitigations follow. First, at least one quality estimator should be kept strictly held out from both loss and filtering, and serve as a monitor estimator. Second, the \emph{filtering} role should be preferred over the \emph{loss} role, because filtering selects among model-independent targets, whereas a differentiable loss invites the separator to synthesize evaluator-pleasing artifacts directly.
Finally, the identical fine-tuning recipe applied to the released baseline, trained on a narrow simulated corpus, failed, while it succeeded from our large-scale simulated pre-training. This indicates that self-training amplifies what the base model can already do, but cannot substitute for a strong, broadly trained starting point.

\section{Conclusion}
The CARTSE systems couple a nearly-unchanged BSRNN baseline with pseudo-labeling, self-training, and multi-objective staged fine-tuning on real recordings, improving on all four metrics in both tracks. Three lessons follow for real-data TSE: pseudo-label generation and filtering matter more than architecture; self-training is powerful but over-reliance on evaluation models invites metric overfitting; and large-scale simulated pre-training is a prerequisite.

\newpage
\section*{AI-Generated Content Disclosure}
Claude (Anthropic) was used for English proofreading of this manuscript, including grammar and spelling correction and sentence-level rewriting. All technical content, experimental work, and scientific claims are the authors' own, and all AI-assisted edits were reviewed and approved by the authors.

\end{document}